# FMA-guided uncertainty-aware Bayesian optimization for nonlinear dynamics optimization

Ruichun Li,[1] Qinglei Zhang,[1,*] and Chao Feng[1]

*[1]Shanghai Synchrotron Radiation Facility, Shanghai Advanced Research Institute, Chinese Academy of Sciences, Shanghai 201204, China*

Nonlinear beam dynamics is a major challenge in low-emittance storage rings, where sextupole fields required for chromaticity correction can limit transverse stability. This study presents an FMA-guided, uncertainty-aware Bayesian optimization (BO) framework for refining an existing storage-ring lattice designed for high-power coherent extreme-ultraviolet (EUV) radiation. Of the 11 sextupole families, two are reserved for chromaticity correction, while the remaining nine serve as optimization variables. The optimization objectives include DA area, the FMA-derived 95.45th-percentile diffusion indicator (D95), and the stable-particle fraction (STABLE), enabling both the extent and dynamical quality of stable motion to be considered. Independent Gaussian-process (GP) models predict the objectives and their uncertainties, which are combined through an upper-confidence-bound acquisition function optimized using warm-start differential evolution. After 50 BO iterations, initial training datasets of 1,025 and 257 points achieve comparable improvements over the baseline. A subsequent extension incorporating the positive-x DA boundary (DA_X) further identifies solutions with substantially enlarged DA_X while maintaining improvements in the other objectives. These results demonstrate the effectiveness of FMA-guided, uncertainty-aware BO in improving the nonlinear beam dynamics of storage ring lattices.

## I. INTRODUCTION

Synchrotron radiation light sources have continuously evolved toward higher brightness and coherence, with fourth-generation storage rings based on multi-bend achromat (MBA) lattices representing a major development in this direction[1,2]. By significantly reducing the natural emittance, these diffraction-limited storage rings (DLSRs) enable substantial improvements in transverse coherence and photon brightness. However, achieving ultralow emittance introduces considerable challenges in nonlinear beam dynamics. Strong focusing and reduced dispersion in compact lattice cells lead to large natural chromaticities, requiring strong sextupole fields for chromaticity correction. The resulting nonlinear magnetic fields can induce amplitude-dependent tune shifts and excite resonances, thereby reducing the dynamic aperture (DA) and momentum acceptance (MA). These effects directly affect injection acceptance and beam lifetime, making nonlinear beam dynamics optimization an essential aspect of modern low-emittance storage ring design[3].

The specific application considered in this work is a storage-ring-based light source designed to generate high-power, fully coherent extreme-ultraviolet (EUV) radiation. Such a source is particularly attractive for applications requiring both high photon flux and high energy resolution, such as high-resolution angle-resolved photoemission spectroscopy (ARPES)[4]. To combine the high repetition rate and stable electron bunches of storage rings with coherent radiation generation, the proposed scheme employs an angular-dispersion-induced microbunching (ADM)[5] mechanism in a bypass line. The storage ring serves primarily as a damping ring, providing high-quality electron beams to the bypass, where transverse-longitudinal coupling induces microbunching and enables coherent EUV radiation generation in the radiator. Following radiation generation, the beam returns to the ring, where synchrotron-radiation damping restores its quality for subsequent cycles. The corresponding lattice design, reported by Lu et al.[6]. adopts a double-bend achromat (DBA) configuration incorporating 12 superconducting damping wigglers, achieving a natural emittance of approximately 0.8 nm and a damping time of approximately 1.4 ms. The present work focuses on further improving the nonlinear beam dynamics of the storage-ring lattice derived from this design.

Surrogate-assisted optimization has been explored in accelerator physics[7-9]. Neural-network models have been used to screen candidate solutions in multi-objective genetic algorithms, while iterative retraining can improve their accuracy near the evolving Pareto front[10-13]. Gaussian-process-based multi-generation optimization has also been applied to storage-ring nonlinear dynamics, where Gaussian-process (GP) predictions are used to rank trial sextupole settings before expensive tracking evaluations[14,15]. However, an effective surrogate model alone does not guarantee that the optimization objectives adequately characterize nonlinear beam dynamics. In particular, DA primarily describes the extent of the stable region in transverse phase space, but does not fully characterize the dynamical quality of particle motion within that region. Different lattice configurations with comparable DA may exhibit substantially different tune-diffusion characteristics and resonance structures.

*Contact author: zhangql@sari.ac.cn

Frequency map analysis (FMA) provides complementary information by revealing tune diffusion and resonance structures across phase space, thereby distinguishing regions with different dynamical properties[16,17]. Incorporating FMA-derived indicators into the optimization objectives makes it possible to evaluate not only the size of the stable region but also the quality of the underlying particle motion. In this study, the DA area is combined with the 95.45th-percentile diffusion indicator (D95) and the stable-particle fraction (STABLE) to guide the optimization. By including these indicators directly in the Bayesian optimization (BO) framework, FMA serves not merely as a post-optimization diagnostic, but as an integral part of the optimization process. Furthermore, the positive-x DA boundary (DA_X) is introduced in a subsequent extension to address the specific requirements associated with injection acceptance.

To efficiently optimize these multiple objectives while accounting for the uncertainty arising from limited training data, Gaussian processes are employed as surrogate models. Unlike conventional deterministic neural-network models, which generally provide point predictions without intrinsic uncertainty estimates, GP provide predictive means and uncertainties within a probabilistic framework. In this study, independent GP models are constructed for the individual optimization objectives, and their predictions are combined through an uncertainty-aware upper-confidence-bound acquisition function. This enables the BO procedure to balance the exploitation of promising regions with the exploration of uncertain regions, while the FMA-derived indicators ensure that the search remains guided by physically meaningful characteristics of nonlinear beam dynamics.

The central objective of this work is to develop an FMA-guided, uncertainty-aware Bayesian optimization framework to further improve the nonlinear beam dynamics of an existing, conventionally optimized storage-ring lattice. The study has four main elements: (i) preserve the baseline chromaticities by reserving two sextupole families for linear chromaticity correction while using the remaining nine families as optimization variables; (ii) incorporate multiple tracking-derived objectives, including DA area, D95, and STABLE, into the BO framework to account for both the extent and dynamical quality of the stable region; (iii) employ independent GP models and an uncertainty-aware acquisition function to guide the search, and investigate the optimization performance with different initial training-set sizes; and (iv) extend the optimization by introducing the DA_X as an additional objective, and explore different candidate-selection strategies to accommodate different physical requirements. The resulting solutions are evaluated against the baseline in terms of nonlinear beam dynamics and momentum acceptance.

## II. METHODS

### A. Chromaticity-Preserving Parameterization

The lattice contains eleven sextupole families, denoted S1–S9, SA, and SB. To identify suitable chromaticity-correction families, the strength of each family was perturbed individually by $\Delta K2 = +1.0$, and the chromaticities were recalculated. The response analysis indicates that S1 and S2 have almost no effect on chromaticity; S6, S7, SA, and SB have relatively small responses; S3 and S9 also contribute appreciably to the vertical chromaticity; S4 and S8 are most effective for horizontal chromaticity; and S5 is most effective for vertical chromaticity.

For each candidate pair of correction families, a $2\times2$ chromaticity-response matrix can be formed. The combinations were ranked using the product of the response-matrix condition number and the norm of its inverse. This criterion favors pairs that can independently control the horizontal and vertical chromaticities while requiring relatively small strength changes for a prescribed chromaticity correction. Here, S4 and S5 are selected as the correction pair. This choice is consistent with the observed response pattern: S4 provides strong control of the horizontal chromaticity, while S5 provides strong control of the vertical chromaticity. To compensate for the chromaticity change induced by the nine free sextupole families and restore the chromaticity to its baseline value, the correction strengths of S4 and S5 are determined by the following linear response equation.

$$R_{45}[\Delta K_{2,S4} \quad \Delta K_{2,S5}]^{\mathrm{T}} = -\sum_{j\in F} r_j\, \Delta K_{2,j}. \tag{1}$$

$R_{45}$ is the $2\times2$ chromaticity-response matrix of S4 and S5, $r_j$ is the two-component response vector of a free sextupole family $j$, and $F$ denotes the nine free families. The correction strengths are obtained by solving this linear system so that the chromaticity changes caused by the nine free families are compensated and the target remains the baseline chromaticity.

### B. FMA-Guided Uncertainty-Aware Bayesian Optimization

#### *1. Decision variables and bounds*

*Contact author: zhangql@sari.ac.cn

The nine free sextupole families are S1, S2, S3, S6, S7, S8, S9, SA, and SB. S4 and S5 are treated as dependent correction variables and are determined from the linear chromaticity-response equation described above. For a free family *i*, the decision variable is expressed as a relative deviation from the baseline strength $K_{i,0}$:

$$\delta_i = \frac{K_i}{K_{i,0}} - 1,$$

$$i \in \{S1, S2, S3, S6, S7, S8, S9, SA, SB\}. \quad (2)$$

The original sampling range is $\pm 20\%$ around the baseline. Within this range, the initial samples are generated using a Sobol sequence in the nine-dimensional parameter space. Ordinary random sampling produces independent and identically distributed pseudo-random numbers and may cluster in certain regions, leaving voids elsewhere. In contrast, a Sobol sequence provides a more uniform and space-filling distribution, achieving better coverage of the parameter space with fewer samples. The BO input normalization intentionally expands this range by a factor of 1.2 to enlarge the parameter search space available to BO beyond the initial sampling range, yielding lower and upper bounds of -0.24 and +0.24 for each relative-deviation variable:

$$x_i = \frac{\delta_i + 0.24}{0.48}, \quad -0.24 \leq \delta_i \leq 0.24. \quad (3)$$

For every proposed nine-dimensional point, the associated S4 and S5 strengths are recalculated to compensate the chromaticity changes. The BO optimizer therefore searches only the nine-dimensional free-variable space, while the final physical configuration contains all eleven sextupole strengths.

### *2. Tracking objectives and FMA-derived indicators*

DA and the FMA indicators are derived from the PELEGANT. The FMA is obtained by establishing a 251×251 uniform grid in the transverse plane ($x \in [-30,30]$ mm, $y \in [1 \times 10^{-6}, 20]$ mm), tracking each particle for 1,024 turns, extracting the working point using the Numerical Analysis of Fundamental Frequencies (NAFF) method[18], and calculating the diffusion rate by comparing the working-point variations between the first and second halves of the tracking. The diffusion rate $D_r$ is defined as

$$D_r = \log_{10}(\frac{\sqrt{\Delta v_x^2 + \Delta v_y^2}}{N}). \quad (4)$$

where $\Delta \nu_x$ and $\Delta \nu_y$ are the differences between the $x$ and $y$ tunes evaluated from the first and second halves of the tracking, respectively, and $N$ is the number of turns. DA is the dynamic-aperture area and represents the transverse phase-space region in which particles remain dynamically stable under the adopted tracking criterion; a larger value is preferred. D95 is the 95.45th-percentile upper $D_r$ extracted from the frequency-map analysis. It characterizes the diffusion level of the bulk of the tracked population rather than the single worst particle, and a smaller value is preferred. STABLE is the fraction of the analyzed tracking space whose particles satisfy the adopted diffusion-based stability threshold; a larger value is preferred. The stability threshold adopted in the present work is the D95 of the baseline data. DA, D95, and STABLE are treated as three distinct outputs, each learned by its own GP model. This choice preserves the distinction between the size of the stable phase-space region and the diffusion characteristics within the scanned region, while allowing the three indicators to contribute directly to candidate ranking.

The three outputs have different numerical ranges and optimization directions. Each target is mapped to a dimensionless interval in which larger values are always better. Standard min–max normalization is applied to DA and STABLE, whereas D95 is reverse-normalized because smaller physical diffusion is preferred. This sign convention is essential for using a maximization-based upper-confidence-bound acquisition function consistently across the three objectives.

### *3. Independent Gaussian-process models*

Three independent Gaussian-process regression models are trained, one for each normalized output. For objective *j*, the posterior prediction at an input x is summarized by a predictive mean $\mu_{\mathrm{j}}(x)$ and a predictive standard deviation $\sigma_{\mathrm{j}}(x)$. The mean represents the model's estimated objective value, whereas the standard deviation quantifies predictive uncertainty. Unlike conventional neural networks that perform deterministic mappings, Gaussian-processes provide an uncertainty estimate, which is important because a candidate may appear promising either because its predicted objective is high or because the model has not yet learned that region well.

In the present work, the Gaussian process surrogate is specified with a Matérn-5/2 covariance kernel multiplied by a signal-variance term. This kernel yields twice-differentiable sample paths and is therefore well suited to engineering problems, whereas the commonly used squared-exponential (RBF) kernel is infinitely differentiable and may over-smooth the response surface. The kernel hyperparameters are optimized by maximizing the log marginal likelihood using the L-BFGS-B optimizer, with 10 random starting points to reduce sensitivity to local optima; the best-performing solution is retained.

### *4. FMA-enhanced acquisition function*

*Contact author: zhangql@sari.ac.cn

The three GP predictions are combined into a scalar acquisition function. Because all normalized objectives are defined such that larger values indicate better performance, an upper-confidence-bound (UCB) term is used for each GP model:

$$A(x) = \sum_{j \in \{\mathrm{DA}, \mathrm{D95}, \mathrm{STABLE}\}} w_j \left[\mu_j(x) + \kappa_j \sigma_j(x)\right]. \quad (5)$$

Here, $\mu_j(x)$ and $\sigma_j(x)$ denote the model-predicted mean and standard deviation, respectively. The weights satisfy $w_{DA} + w_{D95} + w_{STABLE} = 1$ and are set to 1/3. The exploration parameters are $\kappa_{DA} = \kappa_{D95} = \kappa_{STABLE} = 2$. Thus, the acquisition function rewards both high predicted performance and uncertainty, with the uncertainty contribution controlled consistently across the three targets. Under a Gaussian posterior approximation, $\mu \pm 2\sigma$ corresponds approximately to a 95% prediction interval. In this study, FMA-derived indicators are not imposed as independent hard constraints; they are included directly in the weighted acquisition function alongside DA.

#### *5. Warm-start differential evolution*

The acquisition function is optimized using differential evolution (DE). The initial population contains 60 individuals: 20 high-scoring configurations selected from the existing training set, 10 perturbed configurations generated by adding Gaussian noise with distribution $N(0, 0.025^2)$ to selected high-scoring points, and 30 uniformly sampled configurations drawn from the allowed parameter range. This mixture combines exploitation around previously successful settings with broader exploration of the nine-dimensional input domain.

DE proceeds through mutation, crossover, and selection. In each generation, mutation generates a trial direction from selected population members; crossover combines the mutant vector with the current individual to form a trial vector; and selection retains the better individual according to the acquisition value. The inner acquisition search runs for 150 DE generations. After the DE search, the candidates with the highest acquisition values are selected for physical PELEGANT evaluation. Each new physical evaluation is appended to the dataset, after which the three GP models are updated and the process is repeated. The outer BO loop runs for 50 iterations. FIG 1 illustrates the schematic of the FMA-guided Bayesian-optimization loop.

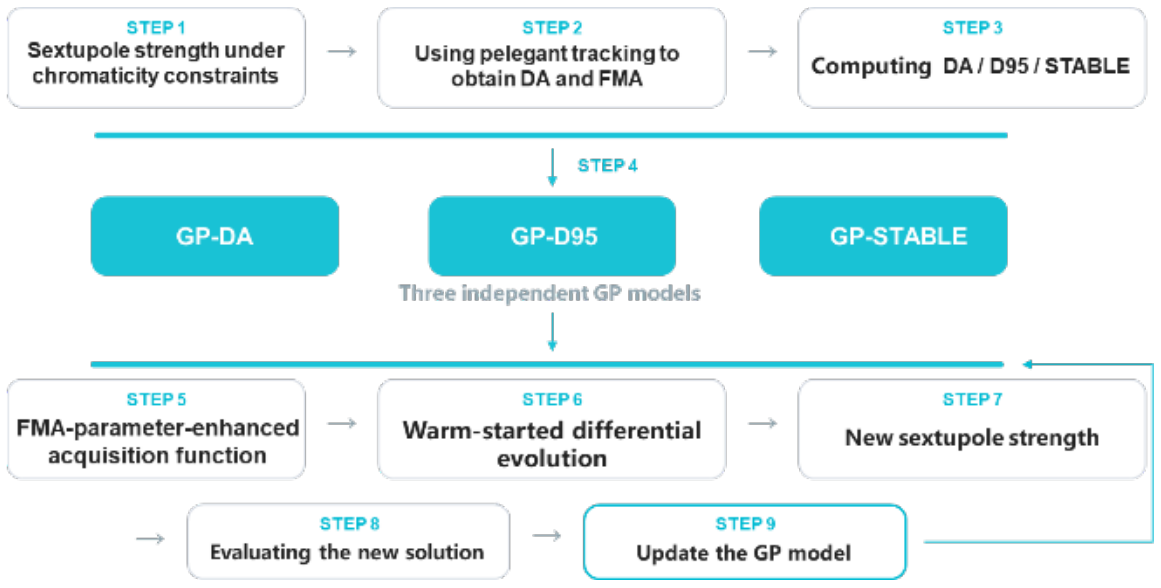

FIG 1. FMA-guided Bayesian-optimization loop.

## III. RESULTS AND DISCUSSION

### A. Analysis of the GP surrogates

The initial dataset used in the first simulation experiment of this study consists of 1,024 nine-dimensional samples generated by a Sobol sequence plus the baseline data, resulting in a total of 1,025 samples. This dataset was divided into training and test sets at a test-to-training ratio of 1:9. To jointly evaluate the predictive accuracy of the three independent GP models on the test set, FIG 2 presents comparisons between the actual and predicted values obtained from the tracking data. The black dashed line denotes the ideal $y = x$ reference, and points closer to this line indicate smaller prediction deviations. The corresponding coefficients of determination $R^2$ values on the test set are 0.687, 0.501, and 0.746 for DA, D95, and STABLE, respectively. Overall, the three GP models capture the main trends of the tracking data, with STABLE and DA achieving moderate predictive accuracy. The predictive accuracy for D95 is somewhat more limited, which motivates the subsequent assessment of uncertainty quantification.

For GP models, the reliability of uncertainty quantification is even more important. FIG 3 further constructs calibration curves using the standardized residual $z = (actual - predicted)/\sigma_{predicted}$, with the theoretical coverage on the horizontal axis and the empirical coverage on the vertical axis; the black dashed line represents perfect calibration. If the empirical coverage is lower than the nominal value, the posterior predictive standard deviation is underestimated and the prediction intervals are overly optimistic; conversely, it indicates that the uncertainty estimates are conservative. Together, FIG 2 and FIG 3 reflect the trustworthiness of the GP models from two perspectives: prediction consistency and interval coverage. The good agreement between the nominal and empirical coverage probabilities indicates that the GP models provide reasonably well-calibrated predictive uncertainties, supporting their use in the subsequent BO process.

*Contact author: zhangql@sari.ac.cn

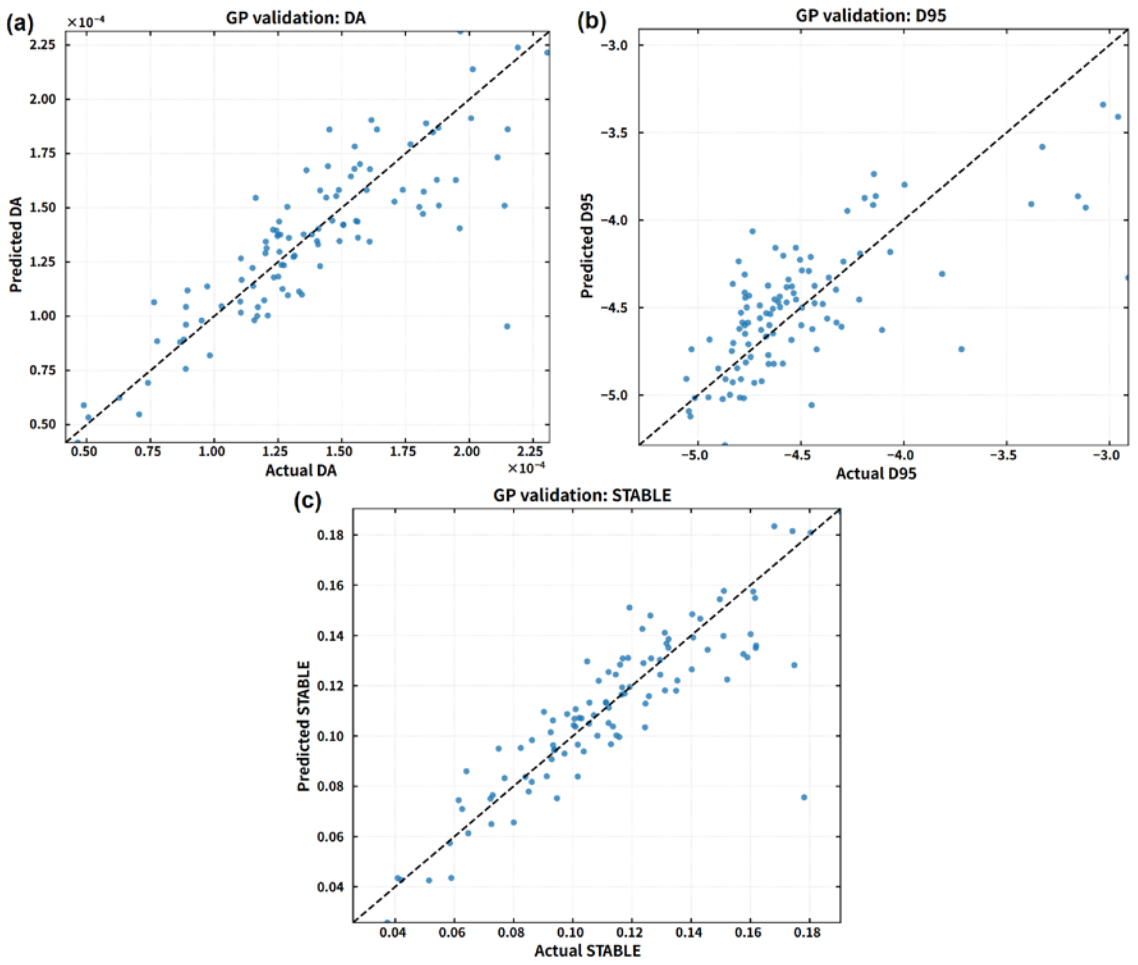

FIG 2. Actual-versus-predicted comparisons for DA, D95, and STABLE on the test set obtained from the three independent GP models. The black dashed line denotes the ideal y=x reference; points closer to this line indicate smaller prediction deviations.

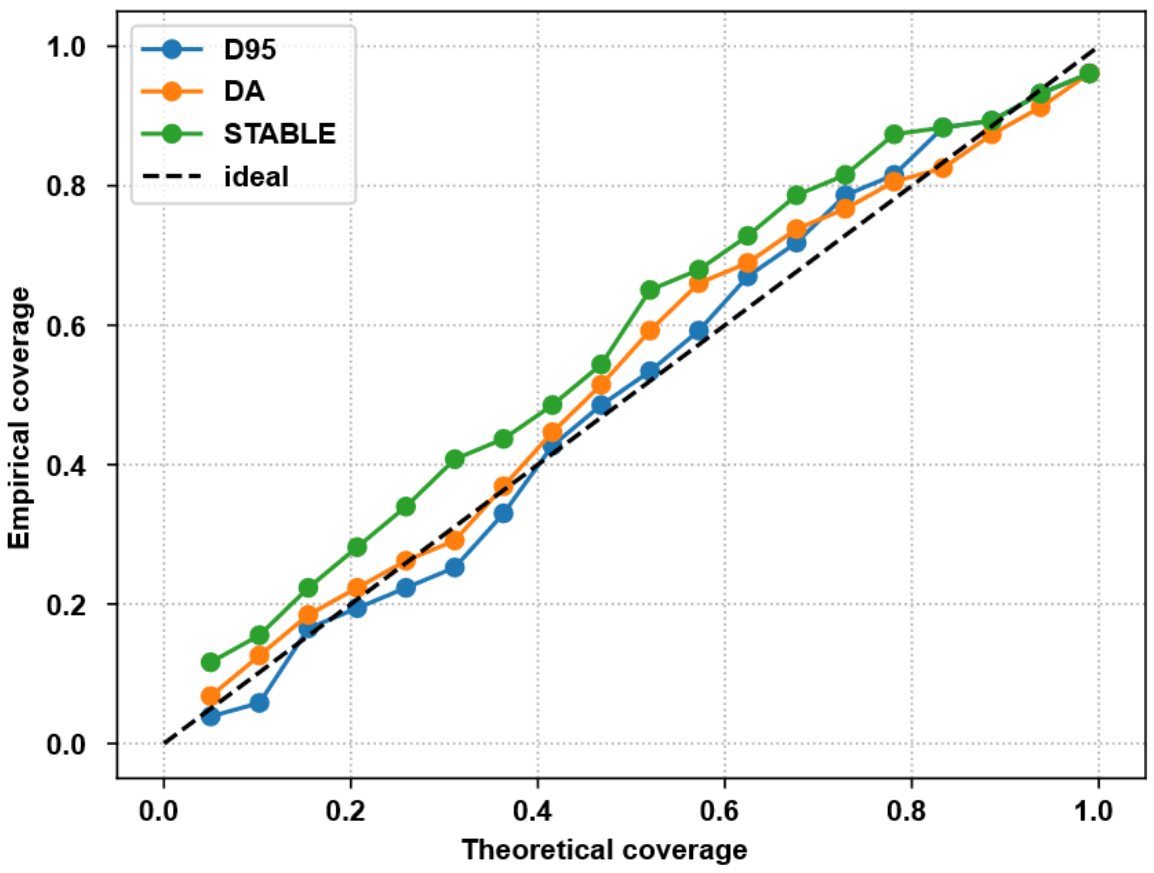

FIG 3. Calibration curves for DA, D95, and STABLE on the test set using the standardized residual. The horizontal axis is the theoretical coverage and the vertical axis is the empirical coverage; the black dashed line denotes perfect calibration.

## B. Analysis of the DA and FMA

Following an additional 50 BO iterations, the 50 candidate solutions generated during the optimization process were ranked using a composite score defined as

$$S_i = \sum_{t \in T} \frac{w_t \left( s_t y_{i,t} - \min_j s_t y_{j,t} \right)}{\max_j s_t y_{j,t} - \min_j s_t y_{j,t}}. \quad (6)$$

For $t \in T = \{DA, D95, STABLE\}$ let $y_{i,t}$ denote the physical value of sample $i$, and let the direction coefficients be $s_{\mathrm{DA}} = s_{\mathrm{STABLE}} = +1$ and $s_{\mathrm{D95}} = -1$, ensuring that all three normalized metrics follow the same optimization direction, with higher values indicating better performance. This composite score provides an overall assessment of the candidate solutions and is used to rank them after the BO iterations.

For the optimization based on the 1,025-point initial training dataset, solution No. 48 achieves the highest composite score of 0.96 among the 50 candidates, compared with 0.59 for the baseline, corresponding to a relative increase of approximately 63%. In terms of DA alone, solution No. 48 reaches 321 $mm^2$, whereas the baseline provides 194 $mm^2$, representing an improvement of approximately 65%. Meanwhile, the D95 value decreases from -4.73 to -5.35, and the STABLE fraction increases from 0.16 to 0.27, corresponding to a relative improvement of approximately 69%. The simultaneous improvements across these metrics demonstrate the effectiveness of the proposed BO procedure in enhancing the nonlinear beam dynamics. FIG 4 compares the FMA results of solution No. 48 and the baseline lattice. The optimized solution exhibits a noticeably enlarged stable-motion region, accompanied by less pronounced resonance structures. These features indicate an improvement in the nonlinear dynamical behavior of the lattice, consistent with the quantitative improvements observed in the composite score and DA.

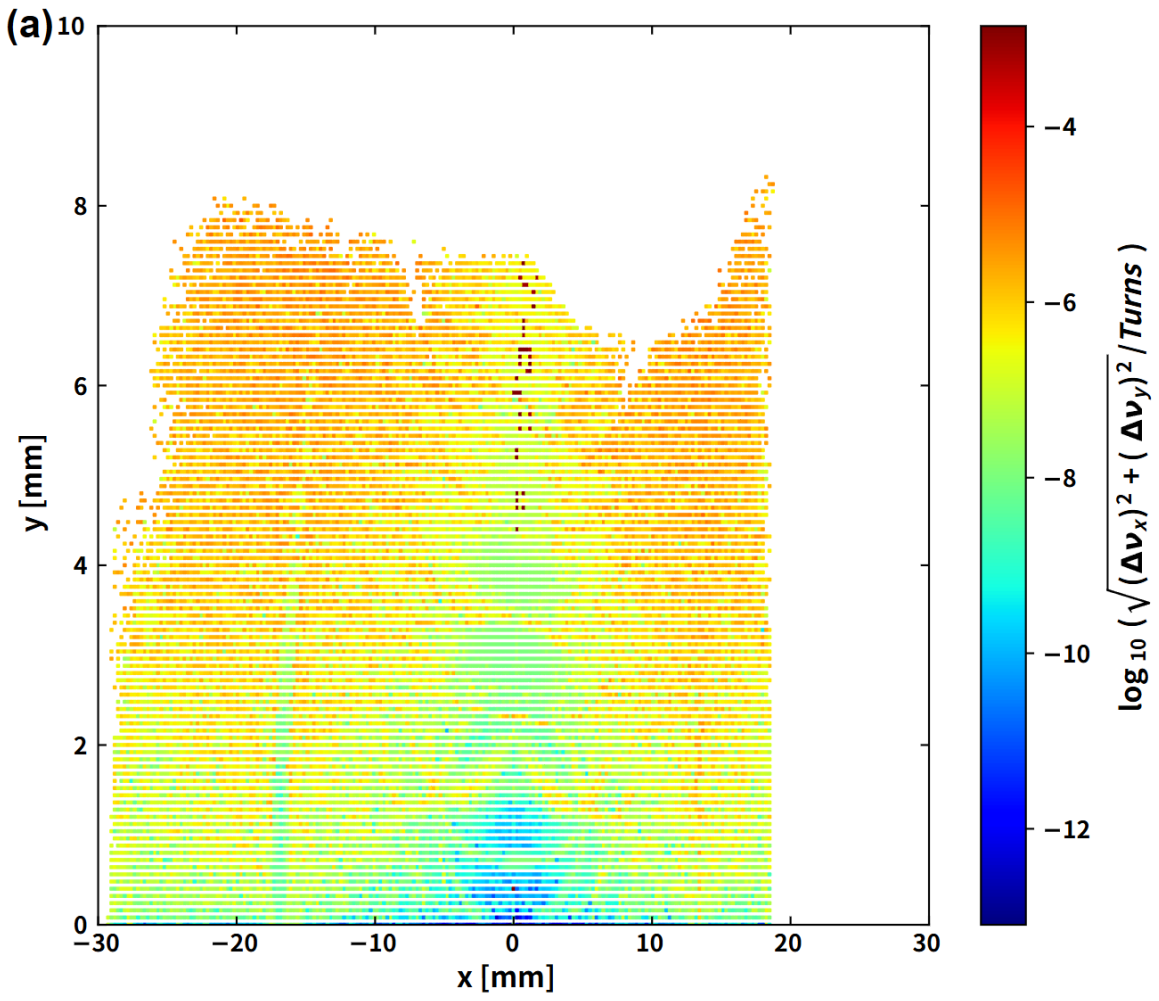

*Contact author: zhangql@sari.ac.cn

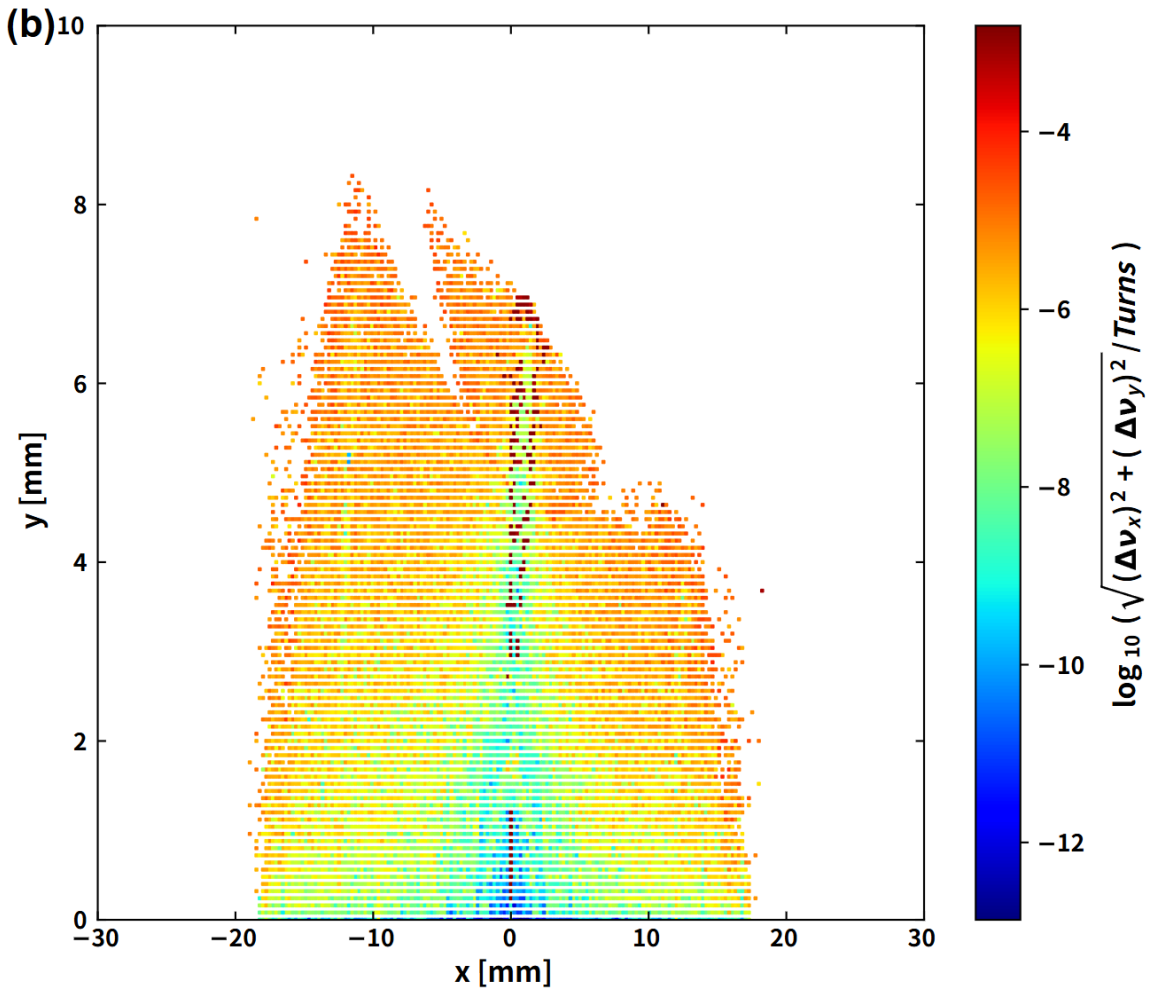

FIG 4. Comparison of the FMA results between the optimized solution (No. 48) and the baseline lattice.

Considering the substantial computational cost associated with generating the 1,025-point initial training dataset, a further experiment was conducted using a significantly smaller dataset while retaining the same BO procedure. Specifically, the initial training dataset consisted of 256 nine-dimensional samples generated using a Sobol sequence, together with the baseline sample, resulting in a total of 257 training points. After 50 BO iterations, solution No. 43 achieves the highest composite score of 0.96 among the 50 candidates, corresponding to a relative increase of approximately 63% over the baseline. Its DA area reaches 327 $mm^2$, representing an improvement of approximately 69%. The corresponding D95 and STABLE values are -5.23 and 0.27, respectively. Compared with the baseline, D95 decreases by 0.50, while STABLE increases by approximately 69%.

FIG 5 presents the FMA results of solution No. 43. Similar to the results obtained for solution No. 48, the FMA reveals an enlarged stable-motion region and less pronounced resonance structures, indicating that the optimization with a substantially smaller initial training dataset achieves comparable improvements in nonlinear beam dynamics. Furthermore, its DA area is slightly larger, while the STABLE fraction remains identical. Although its D95 value is marginally less favorable, the overall optimization performance is comparable between the two solutions. These results demonstrate that the proposed BO procedure can achieve substantial improvements in nonlinear beam dynamics even with a considerably smaller initial training dataset, highlighting its computational data efficiency.

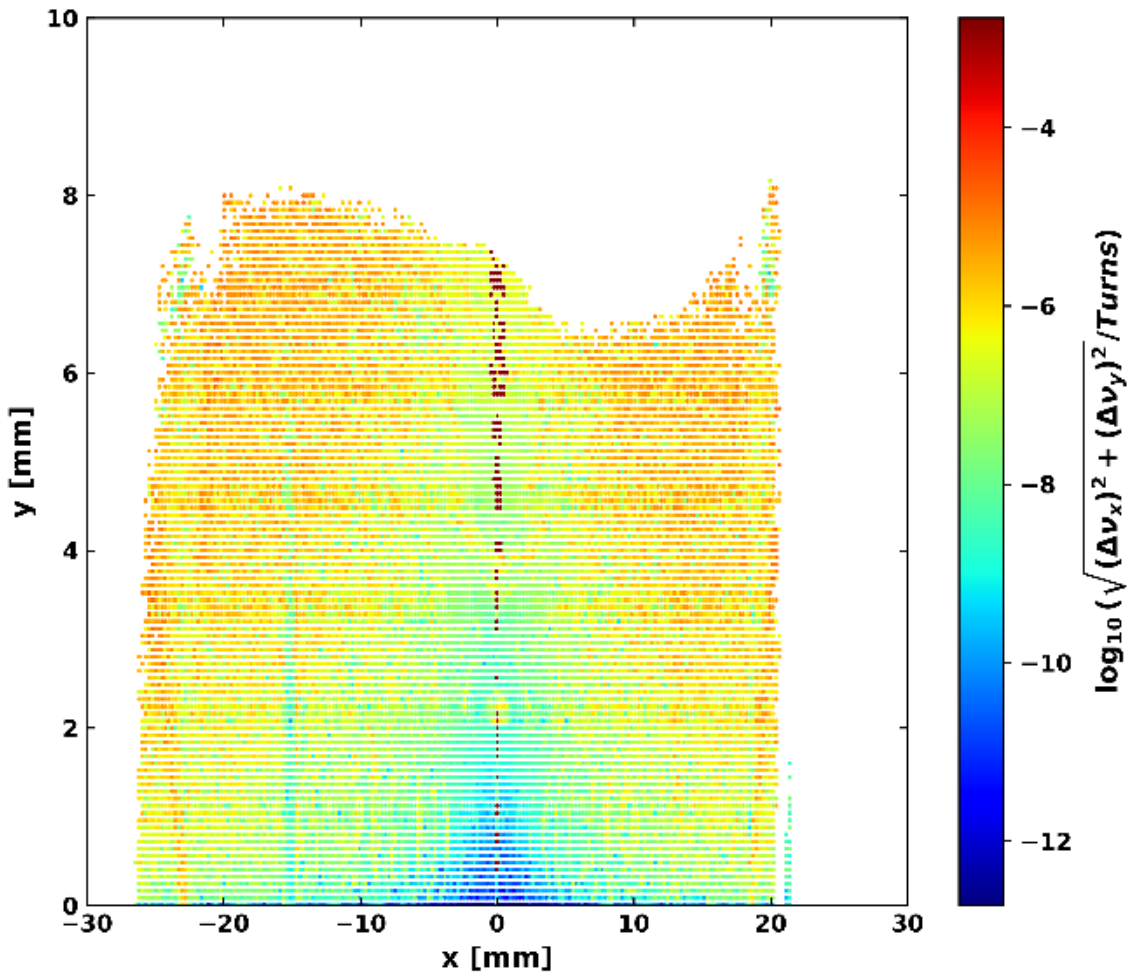

FIG 5. FMA of the optimized solution (No. 43) obtained using the 257-point initial training dataset.

## C. Incorporating the DA_X into the Optimization

In a further extension of the optimization framework, the DA_X is introduced as an additional optimization objective. This parameter is particularly relevant to the transverse acceptance in the positive horizontal direction and can have a significant influence on injection performance. Accordingly, the optimization framework is extended from three to four objectives: DA area, DA_X, D95, and STABLE. The corresponding weights are set to 0.2, 0.2, 0.3, and 0.3, respectively. The acquisition function in Eq. (5) is therefore modified as:

$$A(x) = \sum_{j \in \{\mathrm{DA}, DA_X, \mathrm{D95}, \mathrm{STABLE}\}} w_j \left[\mu_j(x) + \kappa_j \sigma_j(x)\right]. \tag{7}$$

Here, $\mu_j(x)$ and $\sigma_j(x)$ denote the model-predicted mean and standard deviation, respectively. The D95 objective is reverse-normalized so that higher values consistently indicate better performance. The same uncertainty-exploration parameter as in the previous optimization stage is retained.

For this four-objective optimization, the initial training dataset consists of 257 samples, comprising 256 nine-dimensional samples generated using a Sobol sequence and the baseline lattice. Four independent GP models are trained to predict DA, DA_X, D95, and STABLE, respectively. FIG 6 presents the actual-versus-predicted comparisons for the four objectives on the test set. The corresponding coefficients of determination $R^2$ for DA, DA_X, D95, and STABLE are 0.536, 0.611, 0.437, and 0.520, respectively. All four models capture the main trends of the tracking data, although their predictive accuracy varies across the objectives. The models for DA, DA_X, and STABLE exhibit moderate predictive accuracy, whereas the D95 model is somewhat more limited.

*Contact author: zhangql@sari.ac.cn

In addition to evaluating prediction accuracy, the reliability of the GP predictive uncertainties is examined through calibration analysis. FIG 7 shows the calibration curves for the four GP models on the test set, evaluated using standardized residuals. These curves assess the agreement between the theoretical and empirical coverage probabilities of the predictive intervals. Taken together, FIG 6 and FIG 7 provide complementary assessments of the GP models in terms of predictive accuracy and uncertainty calibration. The calibration results provide an additional basis for evaluating the reliability of the predictive uncertainties used in the subsequent BO process.

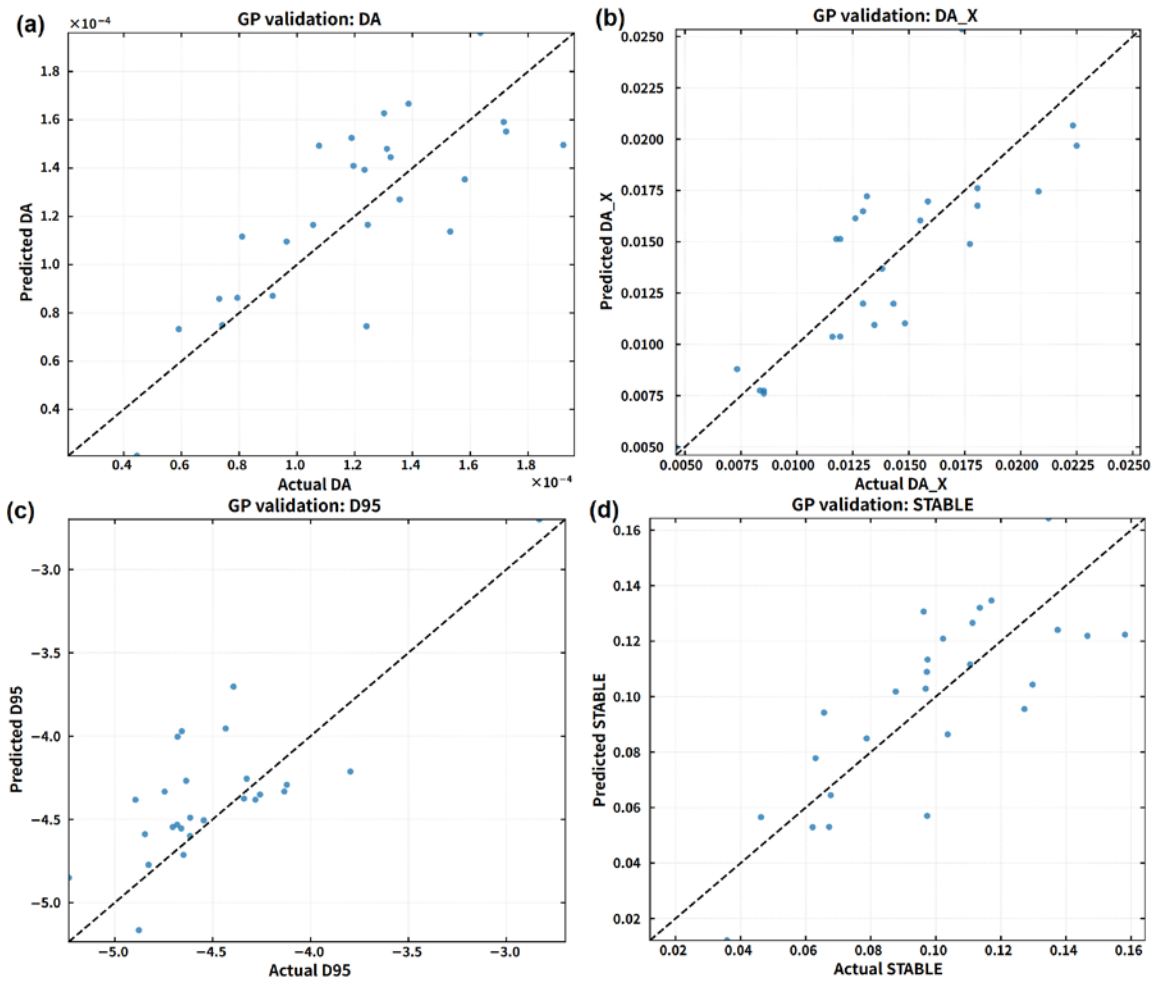

FIG 6. Actual-versus-predicted comparisons for DA, DA_X, D95, and STABLE on the test set obtained from the three independent GP models. The black dashed line denotes the ideal $y=x$ reference; points closer to this line indicate smaller prediction deviations.

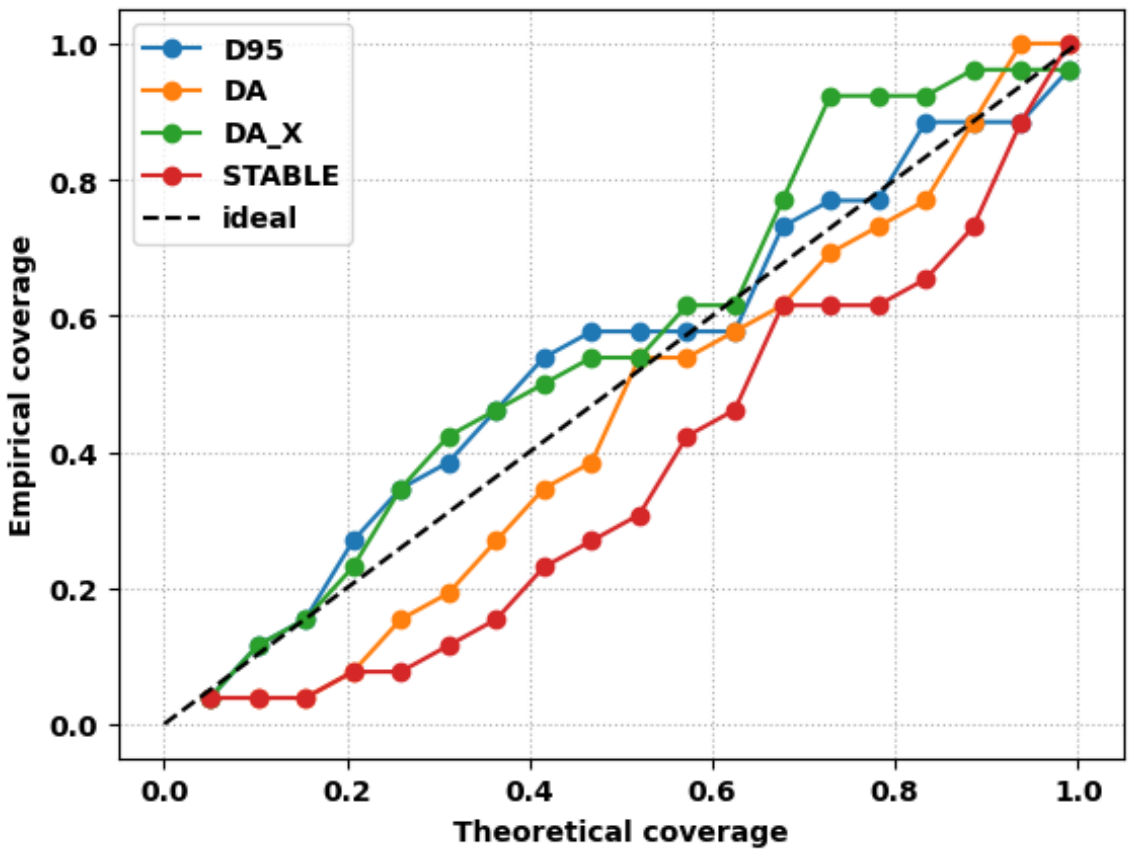

FIG 7. Calibration curves for DA, DA_X, D95, and STABLE on the test set using the standardized residual. The horizontal axis is the theoretical coverage and the vertical axis is the empirical coverage; the black dashed line denotes perfect calibration.

Following the same BO procedure as in the previous optimization stage, 50 candidate solutions are generated and evaluated using the four-objective framework. Based on the composite score, solution No. 43 achieves the highest score of 0.91, compared with 0.58 for the baseline, corresponding to a relative increase of approximately 57%. In terms of individual objectives, solution No. 43 achieves a DA area of 324 $mm^2$, representing an improvement of approximately 67% over the baseline. More importantly, its DA_X reaches 23.8 mm, corresponding to an increase of approximately 38%. The corresponding D95 and STABLE values are -5.14 and 0.27, respectively. Compared with the baseline, D95 becomes 0.41 more negative, while STABLE increases by approximately 69%. These results demonstrate that incorporating DA_X into the optimization framework leads to improvements not only in the overall composite performance but also in the DA_X, while maintaining favorable diffusion and particle-stability characteristics. FIG 8 presents the FMA results of solution No. 43. The optimized solution exhibits an enlarged stable-motion region and less pronounced resonance structures, indicating an overall improvement in the nonlinear beam dynamics. These observations are consistent with the improvements reflected by the four-optimization metrics.

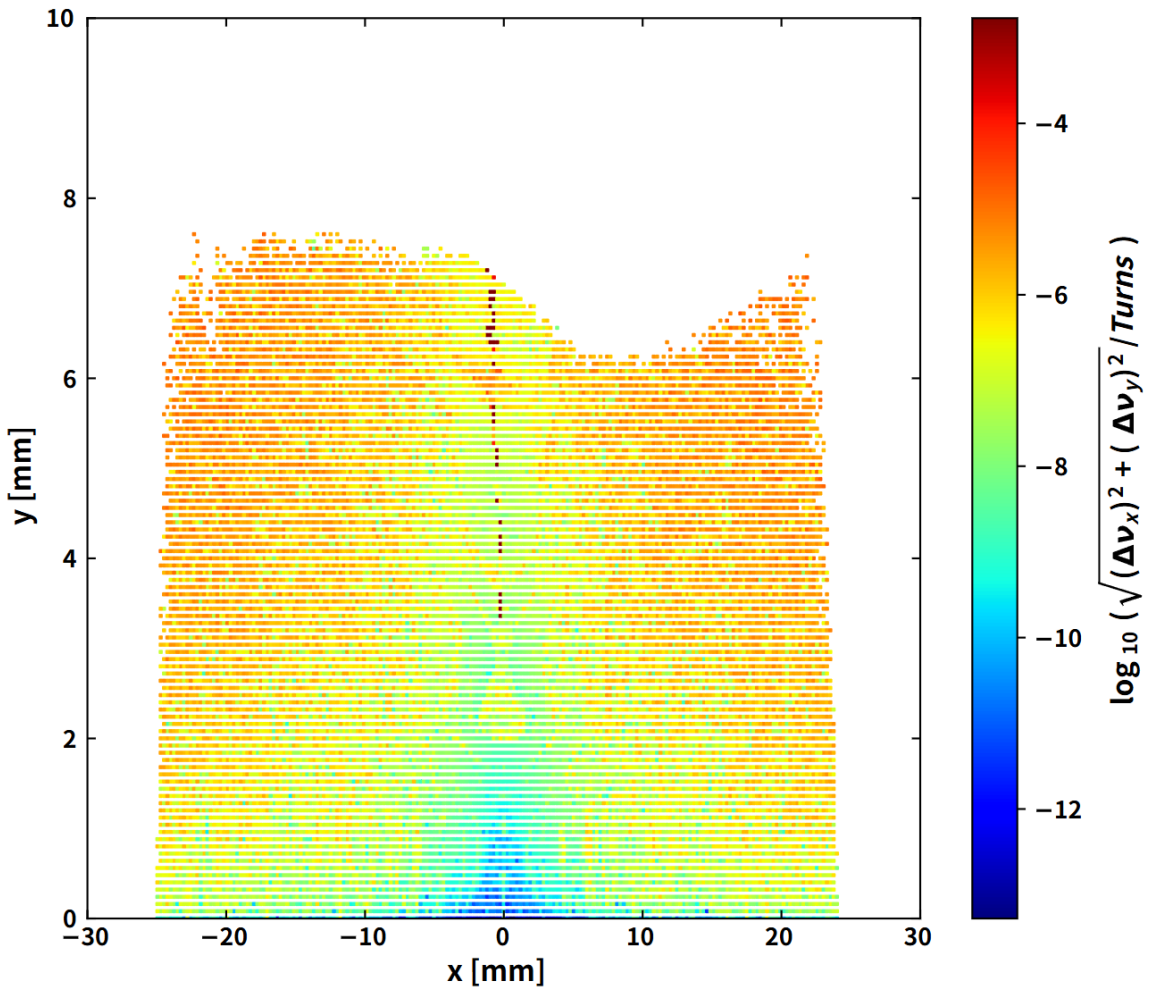

FIG 8. FMA of the optimized solution (No. 43) selected based on the four-objective composite score.

Although solution No. 43 provides the best overall performance according to the four-objective composite score, a different candidate may be preferred when maximizing the DA_X is the primary consideration. To investigate this possibility, the 50 candidate solutions are additionally ranked according to their DA_X values. In this ranking, solution No. 11 exhibits the largest DA_X, reaching 29.4 mm. Its composite score is 0.84, retaining approximately 92% of the score achieved by solution No. 43 and remaining approximately 45% higher than that of the baseline.

The DA area of solution No. 11 is 280 $mm^2$,

*Contact author: zhangql@sari.ac.cn

representing an improvement of approximately 44% over the baseline. Notably, its DA_X is approximately 24% larger than that of solution No. 43 and approximately 71% larger than that of the baseline. The corresponding D95 and STABLE values are -4.84 and 0.23, respectively. Compared with the baseline, D95 becomes 0.11 more negative, while STABLE increases by approximately 44%. Compared with solution No. 43, solution No. 11 exhibits less favorable DA, D95, and STABLE values, reflecting a trade-off between the overall nonlinear performance and the DA_X. Nevertheless, all four metrics remain improved relative to the baseline. FIG 9 presents the FMA results of solution No. 11, which reveal a pronounced extension of the stable-motion region toward the positive-x direction, consistent with its substantially larger DA_X. This result demonstrates that selecting candidates according to a specific physical objective can provide additional flexibility in tailoring the optimized lattice to particular operational requirements.

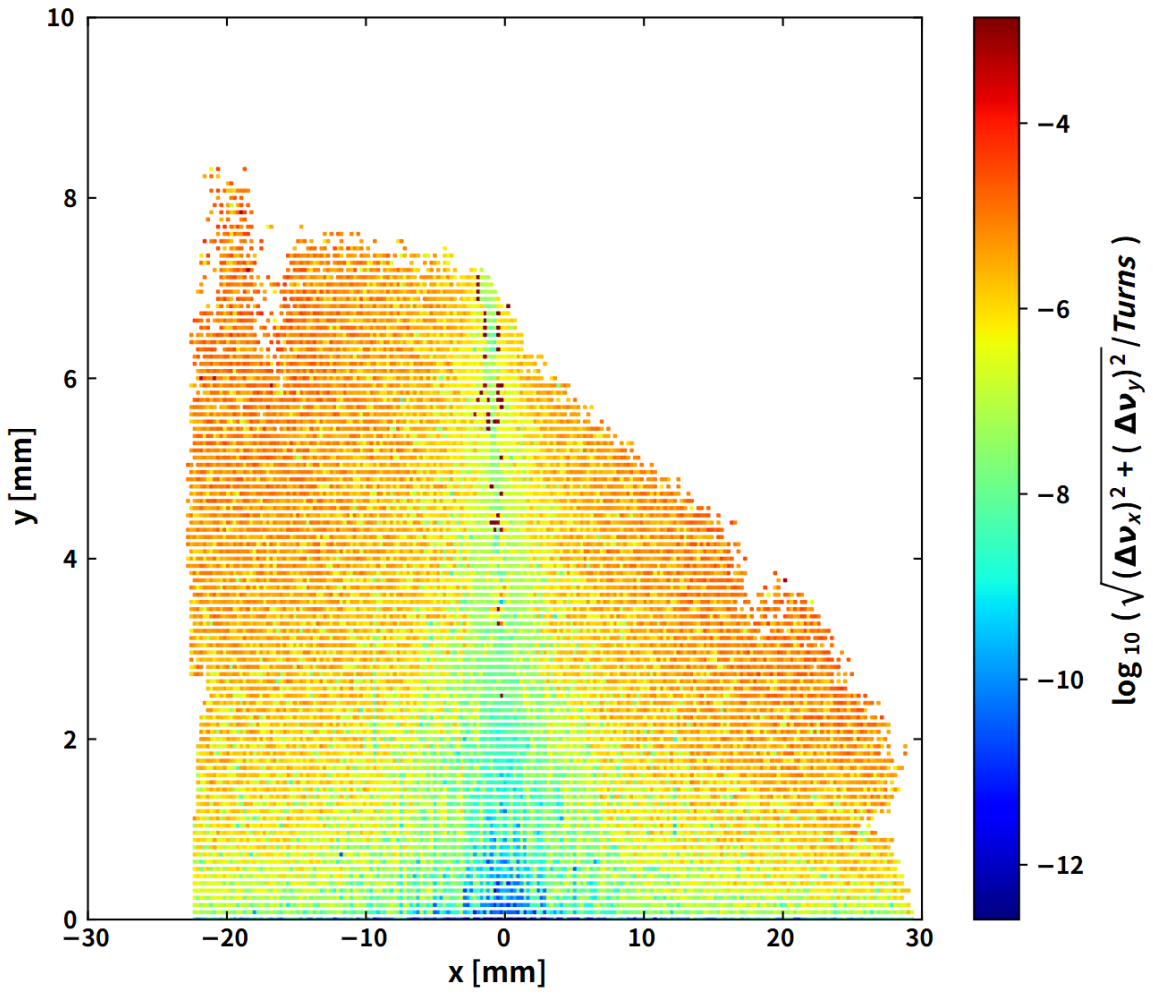

FIG 9. FMA of the optimized solution (No. 11) selected based on the maximum DA_X among the candidate solutions.

The comparison between solutions No. 43 and No. 11 highlights the flexibility of the proposed optimization framework in balancing overall nonlinear beam dynamics against specific physical requirements. While solution No. 43 provides the best overall performance, solution No. 11 achieves a substantially larger DA_X with only a moderate reduction in the composite score. This flexibility allows the selection of optimized lattice configurations to be tailored to different operational priorities, particularly those associated with injection acceptance.

## IV. DISCUSSION

To provide an overall comparison of the optimization results, the DA areas of the selected solutions from different optimization configurations are summarized in FIG 10. The solutions obtained using the initial training datasets of 1,025 and 257 points exhibit comparable DA areas, indicating that reducing the initial training dataset does not substantially compromise the optimization performance. After incorporating DA_X as the fourth optimization objective, the composite-score-based selection (solution No. 43) maintains a DA area comparable to those obtained in the previous three-objective optimizations, while achieving a larger DA_X. Furthermore, selecting the candidate with the maximum DA_X (solution No. 11) leads to a substantially larger positive-x boundary, at the expense of a reduced DA area. Nevertheless, its DA area remains approximately 44% larger than that of the baseline. These comparisons demonstrate the flexibility of the proposed optimization framework in balancing the overall DA performance and the DA_X according to different optimization priorities.

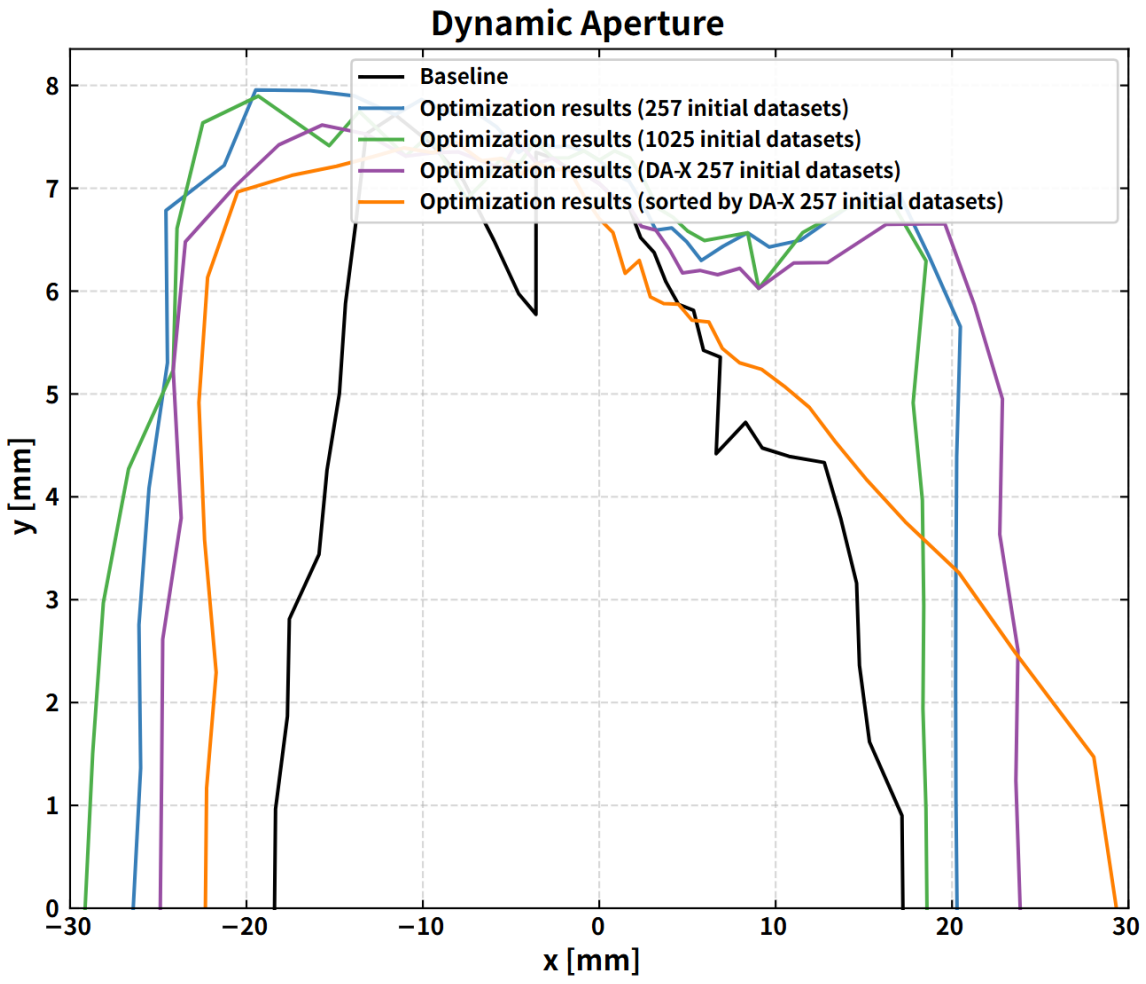

FIG 10. Comparison of the DA areas obtained from different optimization configurations and the baseline lattice.

In addition to DA, the momentum acceptance (MA) of the optimized solutions is evaluated, as summarized in FIG 11. Compared with the baseline, the optimized solutions exhibit a slight reduction in MA, with the lowest value of 2.99% obtained for the optimization using the 257-point initial training dataset. Despite this reduction, the MA remains relatively high and meets our requirements. Therefore, the improvements in DA and DA_X are achieved without a substantial degradation in momentum acceptance.

*Contact author: zhangql@sari.ac.cn

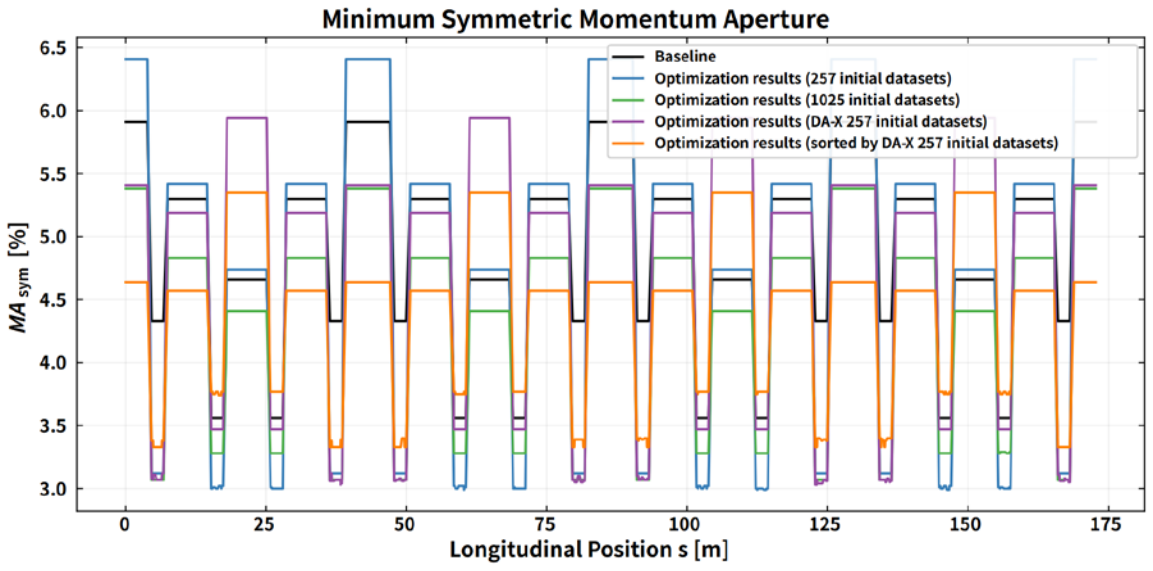

FIG 11. Comparison of the MA obtained from different optimization configurations and the baseline lattice.

## IV. CONCLUSIONS

This study presents an FMA-guided uncertainty-aware Bayesian optimization framework for improving the nonlinear beam dynamics of a pre-optimized storage-ring lattice designed for high-power coherent EUV radiation. By reserving two sextupole families for chromaticity correction and using the remaining nine families as optimization variables, the proposed approach refines the existing lattice while preserving its baseline chromaticities. The three-objective optimization results demonstrate the effectiveness of the proposed framework in improving the nonlinear beam dynamics. To further address the requirements associated with injection acceptance, the DA_X is introduced as a fourth optimization objective. The resulting four-objective optimization achieves simultaneous improvements in DA, DA_X, D95, and STABLE relative to the baseline. Furthermore, different selection strategies can be applied to the BO-generated candidates. In this study, selecting the candidate with the highest DA_X leads to a substantial gain in DA_X, while the other optimization metrics are also clearly improved over the baseline. This demonstrates the flexibility of the proposed framework in adapting the optimization results to different physical requirements. Overall, the results demonstrate that FMA-guided, uncertainty-aware Bayesian optimization provides an effective approach for refining storage ring lattices. By combining multiple tracking-derived objectives with predictive uncertainty and allowing objective-specific candidate selection, the proposed framework enables both comprehensive nonlinear-dynamics improvement and targeted optimization of physically relevant DA boundaries.

## ACKNOWLEDGMENTS

This work is supported by the Major Municipal Special Project of Shanghai Municipality. The authors would also like to thank Dr. Yujie Lu for his valuable contributions to this work.

*Contact author: zhangql@sari.ac.cn

*Contact author: zhangql@sari.ac.cn